\documentclass[twocolumn]{aastex631}   
\usepackage[utf8]{inputenc}
\usepackage{xcolor}
\usepackage[mathlines]{lineno}

\usepackage{amsmath}
\usepackage{multirow}
\usepackage{xcolor}
\usepackage[normalem]{ulem}
\newcommand{\add}[1]{\textcolor{blue}{#1}}
\newcommand{\del}[1]{\textcolor{magenta}{{\iffalse{#1}\fi}}}

\usepackage{xcolor}

\makeatletter
\protected\def\sout{%
    \leavevmode
    \bgroup
    \ULdepth=-.55ex
    \ULset
}
\makeatother

\shorttitle{Formation of SSSs with Short Orbital Periods Driven by Dynamical Friction}
\shortauthors{Liu \& Chen}

\begin{document}


\title{Formation of Supersoft X-ray Sources with Short Orbital Periods Driven by Dynamical Friction }

\author[0009-0005-7325-2756]{Zhi-Qiang Liu}
\affil{School of Science, Qingdao University of Technology, Qingdao 266525, People’s Republic of China;chenwc@pku.edu.cn}
\author[0000-0002-0785-5349]{Wen-Cong Chen}
\affil{School of Science, Qingdao University of Technology, Qingdao 266525, People’s Republic of China;chenwc@pku.edu.cn}
\affil{School of Physics and Electrical Information, Shangqiu Normal University, Shangqiu 476000, People’s Republic of China}



\begin{abstract}
Supersoft X-ray sources (SSSs) were generally thought to be semi-detached white dwarf (WD) binaries, in which a massive WD accretes material from a companion at a rate of $\sim 10^{-7}~M_\odot \rm{yr}^{-1}$. However, it is difficult for low-mass donor stars in short-period SSSs to provide such high mass-transfer rates for stable nuclear burning of accreted material on the WDs' surface. In this work, we propose that the dynamical friction (DF) between a WD binary and an expanding nova shell can efficiently extract orbital angular momentum and drive a high mass-transfer rate like that in SSSs. By studying the influence of the DF process on the mass-transfer stability in the evolution of cataclysmic variables and the formation of SSSs, we first constrain the DF efficiency parameter to be $\alpha=0.2-0.4$. Our detailed binary evolution models can reproduce the observed parameters of two short-period SSSs RX J0537.7$-$7034 and 1E 0035.4$-$7230 when $\alpha=0.3$. During the formation of short-period SSSs, the DF effect is the dominant mechanism driving their orbital evolution and mass transfer. We also obtain the initial parameter space of WD-main-sequence binaries that can evolve toward short-period SSSs.
\end{abstract}


\section{Introduction}
\label{sec:intro}
Supersoft X-ray sources (SSSs) are luminous X-ray sources with high X-ray luminosities of $L_{\rm X}\sim10^{36}-10^{38}~{\rm erg~s^{-1}}$ and extremely soft X-ray spectra whose typical peaks are in the range of $20-100~\rm eV$, corresponding to black-body temperatures of $10^5-10^6~\rm K$ \citep{trum91,grei91,alco96,vant96,kaha97,gans98,cowl02}. The inferred effective stellar radii of SSSs are comparable to those of white dwarfs (WDs) according to the observed luminosities and black-body temperatures \citep{taur23}. The observed characteristics of SSSs are consistent with those of accreting WDs which are steadily or cyclically burning hydrogen-rich material on the surface at a rate of $\sim 10^{-7}~M_\odot~{\rm yr^{-1}}$ \citep{vand92,nomo07}. Therefore, SSSs are generally thought to be close binaries including a WD accreting hydrogen-rich material from a main sequence (MS) or red (sub-) giant  companion. Through steady nuclear burning of accreted matter, massive accreting WDs grow in mass beyond the Chandrasekhar limit, triggering an explosion or collapse. As a consequence, SSSs were proposed to be potential candidates of Type Ia supernovae (SN Ia) progenitors \citep{nomo84,vand92,bran95,li97,maoz14}.

In close binary SSSs, the mean mass-transfer rate can be estimated to $\dot{M}\approx M_{\rm d}/\tau_{\rm th}=3\times 10^{-7}~M_\odot~{\rm yr^{-1}}(M_{\rm d}/M_\odot)^3$ \citep{heuv94}, where $M_{\rm d}$ and $\tau_{\rm th}$ are the mass and thermal timescale of the donor star, respectively.  In WD binaries with massive MS companions ($\sim1.5-2.5~M_\odot$), the mass transfer from the more massive donor stars to the less massive WD can proceed at a rate of $\sim 10^{-7}~M_\odot{\rm yr^{-1}}$ on the thermal timescale \citep{vand92,alco96,nomo07,pods10}. A Monte Carlo simulation also indicated that WD binaries with $0.7-1.05~M_\odot$ WDs and $1.3-2.7~M_\odot$ MS donor stars can produce expected X-ray luminosities of $10^{37}-10^{38}~{\rm erg~s^{-1}}$, WD effective temperatures of $(1-5)\times10^5~\rm K$, and orbital periods of $0.3-1.4~\rm days$ \citep{rapp94}. However, two known SSSs, RX J0537.7$-$7034 \citep{grei00} and 1E 0035.4$-$7230 \citep{schm96,cram97}, have very short orbital periods of $\sim3-4~\rm hours$, which implies low-mass donor stars ($\lesssim0.5~M_\odot$). In these two systems, the magnetic braking (MB) is the dominant mechanism driving mass transfer. Considering the standard MB prescription, the detailed binary evolution model predicted a mass-transfer rate of $\sim10^{-10}-10^{-9}~M_\odot\rm yr^{-1}$, which is $2-3$ orders of magnitude smaller than the threshold required for stable hydrogen burning \citep{vand92,nomo07}. Therefore, short-period SSSs challenge the traditional binary evolution theory \citep{vant97,grei00}.

Some potential mechanisms were proposed to account for the formation of short-period SSSs. RX J0537.7$-$7034 could be a hot low-mass ($0.6-0.7~M_\odot$) WD which is experiencing a residual hydrogen burning phase after a mild
shell flash \citep{sion94,grei00}. In short-period WD binaries, the companion star irradiated by the strong X-ray flux can be excited to produce a strong wind-loss rate of $\sim10^{-7}~M_\odot\rm yr^{-1}$, which drives an efficient angular momentum loss (AML) and produces a high mass-transfer rate through Roche lobe overflow \citep[RLOF,][]{tees98}.  Considering very significant mass loss, non-conservative thermal timescale mass transfer can form short-period SSSs, which are very rare events because of highly constrained initial parameters \citep{king01}.

After nova outbursts, the mass-transfer rate can increase several
orders of magnitude due to the irradiation of red dwarfs \citep{shar86} or the heating of low-mass companions \citep{kove88}. \cite{hill20} showed that the enhanced mass transfer driven by irradiation may play a dominant role in the long-term evolution of cataclysmic variables (CVs) across multiple nova cycles. \cite{ginz21} identified that the irradiation by the WDs' accretion luminosity can heat low-mass companions, driving a self-sustaining mass-transfer rate of $\sim10^{-7}~M_\odot\rm yr^{-1}$ that explains both short-period recurrent novae and long-lived SSSs.  Recently, by detailed binary evolution simulations, \citet{zhao26} found that the irradiation feedback from both the nova eruption and the subsequent accretion luminosity can expand the atmosphere of the companion star and drive a high mass-transfer rate, which can sustain stable hydrogen burning on the surface of the accreting WD in a timescale longer than  $10^{4}~\rm yr$.

If the mass-transfer rate is smaller than $10^{-6}~M_\odot\rm{yr}^{-1}$ in interacting double WD systems, the unstable burning of the accreted helium leads to He-powered nova episodes \citep{shen09}, forming expanding nova shells similar to common envelope structure \citep{ivan13,post14}. The dynamical friction (DF) process between the WD system and the expanding nova shell can efficiently extract the orbital angular momentum and drive the mass transfer rate to increase dramatically \citep{shen15}. Considering a common-envelope-like phase in which the interaction between the expanding nova envelope and the companion could carry away angular momentum, \citet{nele16} investigated the mass-transfer stability in the formation and evolution of CVs. The common-envelope-like ejection can significantly decrease the mass-transfer stability (especially in those systems with low-mass WDs) and substantially influence the total space density of CVs, alleviating the WD mass problem that the predicted WD mass distribution in the theory is not consistent with the observations in CVs \citep{nele16}.

In this work, we investigate whether the DF process between a WD binary and the expanding nova shell can efficiently extract orbital angular momentum and drive a mass-transfer rate to sustain stable hydrogen burning in short-period SSSs. In Section \ref{sec:model}, we describe the stellar evolution code and input physics. Section \ref{sec:prferred range} constrains the efficiency parameter of the DF process. Section \ref{sec:result} presents detailed binary evolution results for two SSSs RX J0537.7$-$7034 and 1E 0035.4$-$7230. In Sections \ref{sec:discussion} and \ref{sec:summary}, we give a brief discussion and summary, respectively.

\begin{figure}
\centering
\includegraphics[width=1.0\linewidth,trim={0 0 0 0},clip]{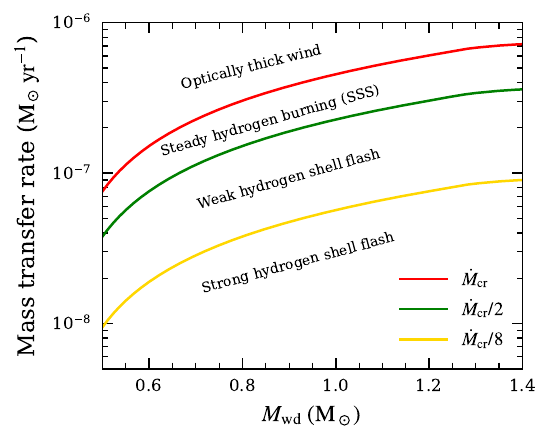}
\caption{Mass-transfer rates as functions of WDs' masses in WD binaries with solar composition donor stars. The red, green, and yellow curves represent $\dot{M}_{\rm cr}$, $\dot{M}_{\rm cr}/2$, and $\dot{M}_{\rm cr}/8$, respectively. These curves divide the mass-transfer rate vs. WD mass plane into four regions as follows: optically thick wind, steady hydrogen burning (i.e., SSS phase), weak hydrogen shell flash, and strong hydrogen shell flash.}
\label{fig:1}
\end{figure}

\section{Stellar evolution code and input physics}
\label{sec:model}

\subsection{Stellar Evolution Code}
\label{sec:code}
The progenitors of SSSs are thought to be binary systems consisting of a WD and an MS companion star in a circular orbit. We use the binary module in the Modules for Experiments in Stellar Astrophysics \citep[MESA, version r-12115;][]{paxt11,paxt13,paxt15,paxt18,paxt19} to model the evolution of WD-MS binaries. In the calculation, the WD is regarded as a point mass, and the companion star is assumed to be an MS star with a composition of $X = 0.70,Y = 0.28,$ and $ Z = 0.02$. We adopt the "Reimers" wind setting options with a scaling factor of $0.5$ in the schemes including $hot\_wind\_scheme$, $cool\_wind\_AGB\_scheme$, and $cool\_wind\_RGB\_scheme$ \citep{reim75}. Once the companion star fills its Roche lobe, the mass-transfer rate ($\dot{M}_{\rm tr}$) is calculated by adopting the "Kolb" mass-transfer scheme \citep{kolb90}. The MESA code always runs until the system undergoes dynamically unstable mass transfer, the stellar age exceeds a Hubble time ($14~\rm Gyr$), or the time step is smaller than the minimum time step limit.

\subsection{Mass-growth process of accreting WDs}
\label{sec:mass_accumulation}

During the accretion, the mass growth of accreting WDs depends on the mass-accumulation efficiency of the accreted hydrogen-rich material converted into heavier elements through nuclear burning. The accreting hydrogen undergoes the steady burning if the accretion rate is in a special range. The upper limit of accretion rates for steady hydrogen burning is \add{\citep{hach99}}
\begin{equation}
\dot{M}_{\rm cr}=5.3\times10^{-7}\frac{1.7-X}{X}\left(\frac{M_{\rm wd}}{M_{\odot}}-0.4\right)M_{\odot}\,{\rm yr}^{-1},
\end{equation}
where $M_{\rm wd}$ is the WD mass and $X$ is the hydrogen abundance of the accreted material. 

If $\dot{M}_{\rm tr}>\dot{M}_{\rm cr}$, the accreted hydrogen is thought to be converted into helium at a rate of $\dot{M}_{\rm cr}$ through the steady burning on the WD surface and the excess material is ejected in the form of optically thick winds \citep{kato94}. When $\dot{M}_{\rm cr}/2 \le \dot{M}_{\rm tr} \le \dot{M}_{\rm cr}$ (which is slightly different to the range for SSSs adopted in \citet{nomo07}), the hydrogen shell steadily burns and the accreting WD is assumed to appears as a SSS. When $\dot{M}_{\rm cr}/8 \le \dot{M}_{\rm tr} < \dot{M}_{\rm cr}/2$ and $\dot{M}_{\rm tr} < \dot{M}_{\rm cr}/8$, the weak and strong hydrogen shell flashes will be triggered, respectively. Figure~\ref{fig:1} illustrates four regions mentioned above in the mass-transfer rate versus WD mass plane. When the weak hydrogen shell flashes occur, no mass is thought to be lost from the WD surface \citep{wang10}. In summary, the mass-accumulation efficiency for hydrogen shell burning is expressed as
\begin{equation}
\eta_{\rm H} =
\begin{cases}
\dfrac{\dot{M}_{\rm cr}}{\dot{M}_{\rm tr}},
& \dot{M}_{\rm tr} > \dot{M}_{\rm cr}, \\[6pt]
1,
& \dot{M}_{\rm cr} \geq \dot{M}_{\rm tr}
\geq \dfrac{1}{8}\dot{M}_{\rm cr}, \\[6pt]
0,
& \dot{M}_{\rm tr} < \dfrac{1}{8}\dot{M}_{\rm cr}.
\end{cases}
\end{equation}

After the accreted hydrogen converts into helium, the gradual accumulation of the helium layer ignites helium burning. Subsequently, the helium shell flashes could eject a part of the accumulated helium material from the WD surface \citep{kato89}. During the helium burning, the accumulation efficiency can be estimated to be \citep{hach99}
\begin{equation}
\begin{gathered}
\eta_{\rm He} = \\[-2pt]
\begin{cases}
-0.175\left(\log\dot{m}_{\rm he}+5.35\right)^2+1.05,
& -7.8 < \log\dot{m}_{\rm he} < -5.9, \\[3pt]
1,
& -5.9 \leq \log\dot{m}_{\rm he} \leq -5.0,
\end{cases}
\end{gathered}
\label{eq:eta_he}
\end{equation}
where $\dot{m}_{\rm he}=\eta_{\rm H}\dot{M}_{\rm tr}/M_{\odot}\,{\rm yr}^{-1}$ is the mass-growth rate of helium on the WD surface. During the accretion, the mass-growth rate of the accreting WD is $\dot{M}_{\rm wd}=\eta_{\rm He}\eta_{\rm H}\dot{M}_{\rm tr}$. The excess material is assumed to be ejected from the surface of the WD and forms an expanding nova shell surrounding the WD binary. Therefore, the mass-ejection rate in the DF process can be estimated as $\dot{M}_{\rm ej}=(1-\eta)\dot{M}_{\rm tr}$, where $\eta=\eta_{\rm H}\eta_{\rm He}$ is the total mass-accumulation efficiency.

\subsection{Dynamical friction process}
\label{sec:df_model}

During the unstable burning of accreting hydrogen and helium shell flashes, the ejected material will form an expanding nova shell, which will be ejected to infinity via dynamical friction between the binary system and the expanding nova shell. The ejection of the nova shell can be regarded as equivalent to a physical process in which the material is ejected to infinity from the inner Lagrange point. Therefore, the specific orbital energy extracted by the ejected material can be written as \citep{shen15}
\begin{equation}
\Phi_{L1}=-\frac{G\left(M_{\rm wd}+M_{\rm d}\right)}{a}f(q),
\label{eq:phi_l1}
\end{equation}
where $a$ and $q=M_{\rm d}/M_{\rm wd}$ are the orbital separation and
the mass ratio of the WD binary, respectively. The dimensionless function $f(q)$ is given by \citep{shen15}
\begin{equation}
f(q)=\frac{1/(1+q)}{1-x_{\rm L1}}+\frac{q/(1+q)}{x_{\rm L1}}-\frac{1}{2}\left(\frac{1}{1+q}-x_{\rm L1}\right)^2,
\label{eq:fq}
\end{equation}
where $x_{L1}$ is the distance from the center of the donor to the
$\rm L1$ Lagrange point in units of the orbital separation. The
dimensionless function $f(q)$ is in a range of $1.4-2.0$
when $q=0.1-3$.

If a fraction $\alpha$ of the energy required to eject the nova shell is supplied by the orbital binding energy, the rate of orbital energy loss in the DF process is
\begin{equation}
\dot{E}_{\rm df}=-\alpha\dot{M}_{\rm ej}f(q)\frac{G\left(M_{\rm wd}+M_{\rm d}\right)}{a}.
\label{eq:Edot_df}
\end{equation}
The loss of orbital energy is accompanied by a corresponding loss of
AML. In WD binaries with circular orbits, the relation between the rate of orbital energy loss and that of AML satisfies $\dot{J}_{\rm df}=\dot{E}_{\rm df}/\Omega$, where $\Omega$ is the orbital angular velocity. Therefore, the rate of AML due to the DF can be expressed as
\begin{equation}
\dot{J}_{\rm df}=-\alpha\dot{M}_{\rm ej}f(q)\frac{G\left(M_{\rm wd}+M_{\rm d}\right)P_{\rm orb}}{2\pi a}.
\label{eq:Jdot_df}
\end{equation}
where $P_{\rm orb}$ is the orbital period. It is clear that a large $\alpha$ naturally results in an efficient AML for a specific WD binary. Therefore, the $\alpha$ is efficiency parameter describing the efficiency carrying away angular momentum during the DF process.

\subsection{AML mechanisms}
During the evolution of WD binaries, the AML plays an important role in driving the mass and influencing the orbital evolution. In this work, we consider four AML mechanisms including the gravitational radiation, mass loss, MB, and DF. Therefore, the total rate of orbital AML is 
\begin{equation}
\dot{J}_{\rm orb}=\dot{J}_{\rm gr}+\dot{J}_{\rm ml}+\dot{J}_{\rm mb}+\dot{J}_{\rm df},
\label{eq:jdot_total}
\end{equation}
where $\dot{J}_{\rm gr}$, $\dot{J}_{\rm ml}$, $\dot{J}_{\rm mb}$, and $\dot{J}_{\rm df}$ are the rates of AML due to gravitational radiation, mass loss, MB, and DF, respectively. The stellar winds of the donor star and the mass ejection of the accreting WD are assumed to carry away the specific orbital angular momentum of the donor star and the accretor, respectively. If the donor star possesses both a convective envelope and a radiative core, the MB process with the standard prescription given by \cite{rapp83} in with a MB index of $\gamma=4$ \citep{verb81} operates.

\begin{figure*}
\centering
\includegraphics[width=1.0\linewidth,height=0.48\textheight,trim={0 0 0 0},clip]{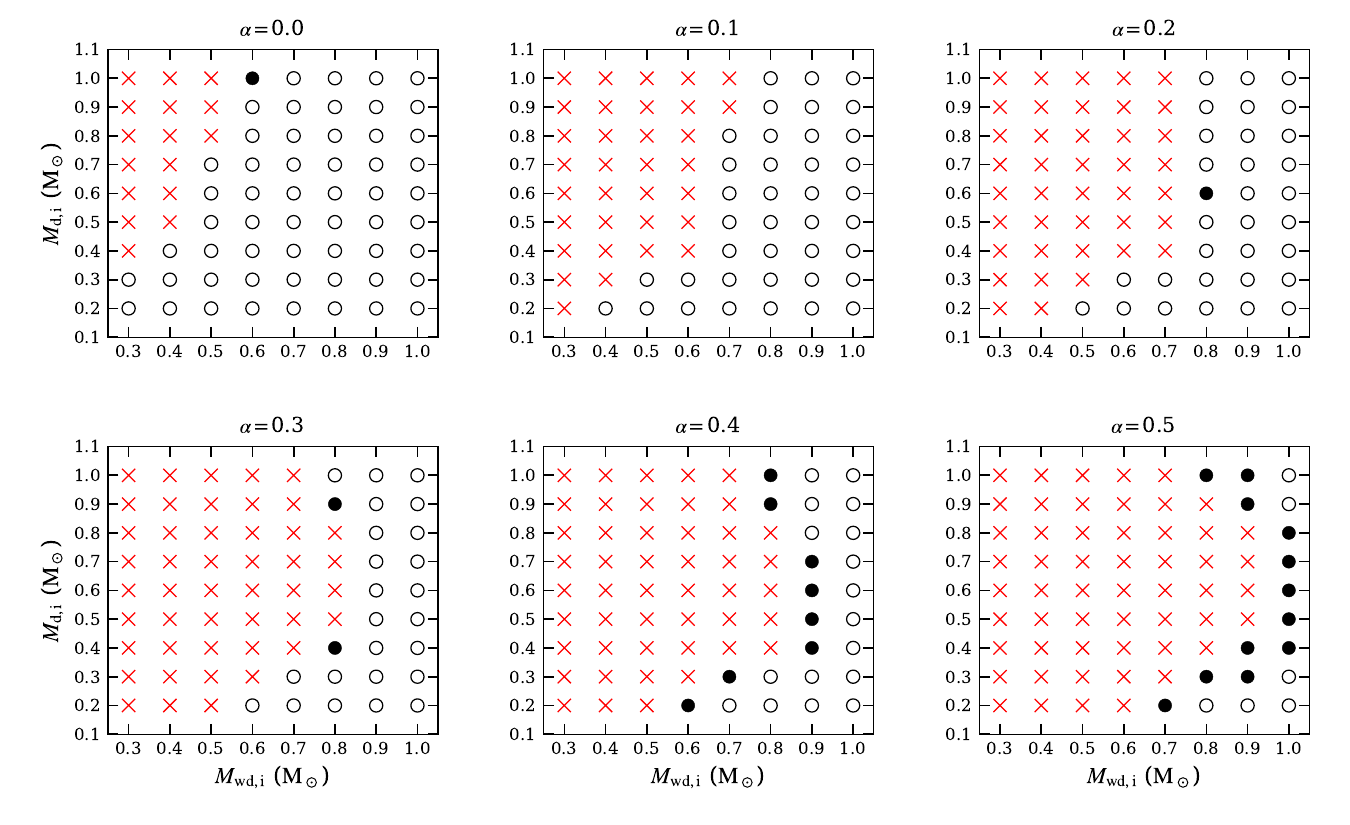}
\caption{Distribution of the stability of mass transfer of WD-MS binaries at the onset of mass transfer in initial WD mass vs. donor-star mass diagram. Similar to \cite{nele16}, we take suitable initial orbital periods to ensure that the donor stars will fill soon their Roche lobes after the MESA code runs. The red crosses, black open circles, and black filled circles represent those systems undergoing dynamically unstable mass transfer, dynamically stable mass transfer, and SSS phase (the timescale is longer than $10^4~\rm yr$), respectively. In the six panels, $\alpha = 0.0$, $0.1$, $0.2$, $0.3$, $0.4$, and $0.5$.}
\label{fig:2}
\end{figure*}

\begin{deluxetable}{lcc}
\tablecaption{Comparison between the Observed Constraints and Our Best  Models for RX J0537.7$-$7034 and 1E 0035.4$-$7230
\label{tab:1}}
\tablehead{
\multicolumn{1}{l}{\textbf{RX J0537.7$-$7034}} &
\colhead{\textbf{Observed}} &
\colhead{\textbf{Best}}\\
&\colhead{\textbf{Constraints}} &
\colhead{\textbf{Models}}}

\startdata
Orbital period (day)
& $0.147^{(1)}$
& $0.147$ \\
WD mass ($M_{\odot}$)
& ${0.6 \pm 0.2}^{(1)}$
& $0.798$ \\
Donor mass ($M_{\odot}$)
& ${0.35 \pm 0.02}^{(1)}$
& $0.365$ \\
mass-transfer rate ($M_{\odot}{\rm yr}^{-1}$)
& ${\sim 10^{-7}}^{(1)}$
& $1.5 \times 10^{-7}$ \\
\hline
\multicolumn{3}{l}{\textbf{1E 0035.4$-$7230}} \\
\hline
Orbital period (day)
& $0.172^{(2-4)}$
& $0.172$ \\
WD mass ($M_{\odot}$)
& $0.5-1.4^{(3,5)}$
& $0.874$ \\
Donor mass ($M_{\odot}$)
& $0.4-0.5^{(3)}$
& $0.478$ \\
mass-transfer rate ($M_{\odot}{\rm yr}^{-1}$)
& ${\sim 10^{-7}}^{(4)}$
& $1.80 \times 10^{-7}$ \\
\enddata

\tablerefs{
(1) \citet{grei00};(2) \citet{schm96};(3) \citet{cram97};(4) \citet{vant98};(5) \citet{kaha99}.}

\end{deluxetable}

\begin{figure*}
\centering
\includegraphics[width=0.9\linewidth,height=0.55\textheight,trim={0 0 0 0},clip]{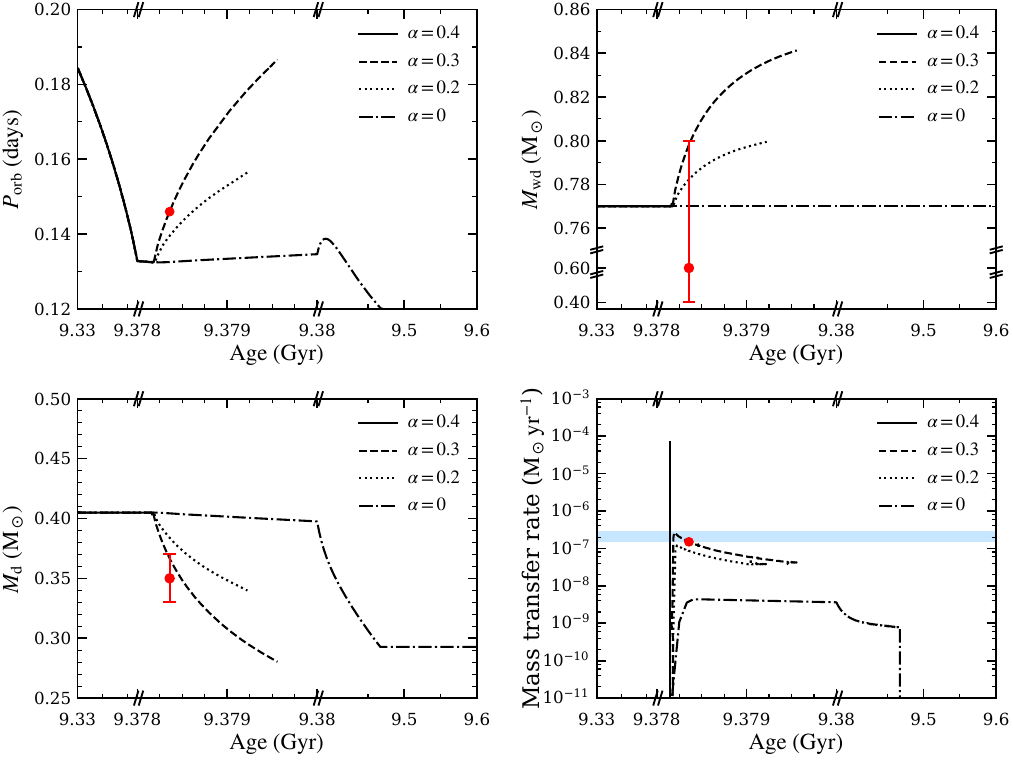}
\caption{Evolutionary sequences of a WD binary with $M_{\rm wd,i}=0.77~M_\odot$, $M_{\rm d,i}=0.405~M_\odot$, and $P_{\rm orb,i}=0.8~\rm{days}$ in orbital period vs. stellar age (top left panel), WD mass vs. stellar age (top right panel), donor-star mass vs. stellar age (bottom left panel), and mass-transfer rate vs. stellar age (bottom right panel) diagrams. The solid, dashed, dotted, and dashed-dotted curves represent the evolutionary tracks when $\alpha=0.4$, $0.3$, $0.2$, and $0$, respectively. The red filled circles with error bars indicate the observed parameters of J0537. The light blue shaded region in the bottom right panel represents the stable hydrogen burning region of mass-transfer rates.} 
\label{fig:3}
\end{figure*}

\begin{figure}
\centering
\includegraphics[width=1.0\linewidth,height=0.4\textheight,trim={0 0 0 0},clip]{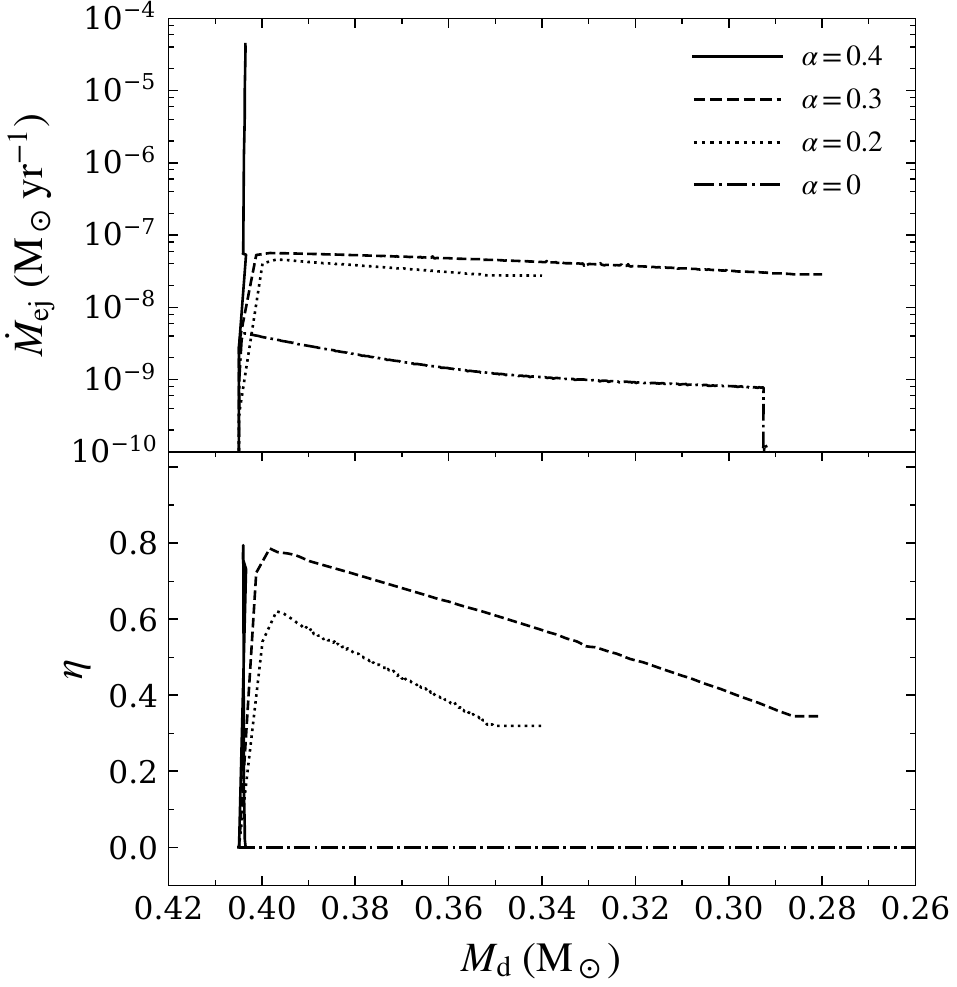}
\caption{Evolution of the WD binary in Figure \ref{fig:3} in the mass-ejection rate vs. donor-star mass (top panel) and mass-accumulation efficiency vs. donor-star mass (bottom panel) diagrams.}

\label{fig:4}
\end{figure}

\begin{figure}
\centering
\includegraphics[width=0.95\linewidth,height=0.28\textheight,trim={0 0 0 0},clip]{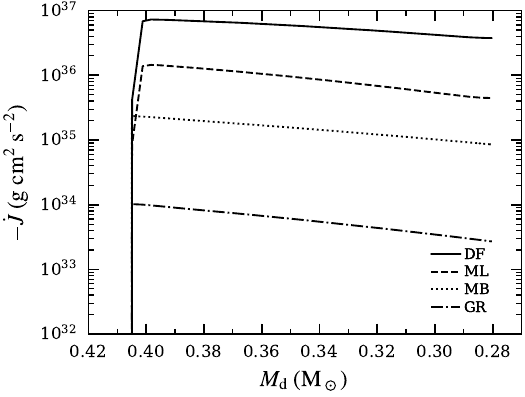}
\caption{Evolution of the J0537-like system (i.e., $\alpha=0.3$) in the rates of AML vs. donor-star masses diagram. The solid, dashed, dotted, and dashed-dotted curves correspond to the rates of AML due to DF, mass loss, MB, and gravitational radiation, respectively.}
\label{fig:5}
\end{figure}

\section{Constraining the efficiency parameter of DF process}
\label{sec:prferred range}
The efficiency parameter $\alpha$ plays a key role in influencing the evolution of WD binaries when the DF process is included. However, $\alpha$ was treated as a free parameter in the range of $0-1$ in the work of \cite{shen15}.  Considering the AML by the interaction between the expanding nova envelope and the companion in a common-envelope-like phase, \cite{nele16} investigated the mass-transfer stability when WD-MS binaries evolve toward cataclysmic variables (CVs). When $\alpha=0.4$, they found that nova outbursts can destabilize the mass transfer of the pre-CVs with low-mass WDs, providing a plausible explanation for the observed scarcity of low-mass WDs in CVs populations \citep{zoro11,pala22}.

\cite{nele16} assumed that the orbital energy of the system is consumed to overcome the binding energy of the ejected mass at the donor star's location. However, the orbital energy is considered to equivalently conquer the binding energy at the L1 point in the DF process \citep{shen15}. Therefore, the rate of AML in \cite{nele16} is smaller than that in the DF process. Although these two models are different, their work provides us an inspiration to constrain the efficiency parameter of the DF process before we model the formation of short-period SSSs.

Considering different efficiency parameters, we have simulated the evolution of a large number of WD-MS binaries in order to investigate the influence of DF on the mass-transfer stability and formation of SSSs. Similar to \cite{nele16}, initial orbital periods are taken to be slightly longer than the one at which RLOF starts. During the mass transfer, the optically thick wind occurs only for massive WDs with $M_{\rm wd}\ge0.6~M_\odot$ \citep{kato09,kato11}. Furthermore, it strongly depends on the accretion rates whether or not the optically thick wind occurs \citep{cui22}. Actually, a common envelope could be formed when $\dot{M}_{\rm tr}>\dot{M}_{\rm cr}$. Compared with the optically thick wind scenario, the common-envelope-wind model was discovered to extend the parameter space for type Ia supernovae to less massive WDs \citep{meng17}. For simplicity, we extrapolate the optically thick wind model to the case of less massive WDs with masses below $0.6~M_\odot$.

Our simulated results are summarized in Figure \ref{fig:2}. When $\alpha=0,0.1$, and 0.2, the mass transfer is stable in some WD binaries with $M_{\rm wd}\le0.5$, which is in conflict with the lack of known CVs with low-mass WDs \citep{zoro11}. According to equation (7), a larger $\alpha$ yields a more efficient AML, driving a higher mass-transfer rate. Therefore, the DF process with a relatively large $\alpha$ ($0.2-0.5$) is more prone to produce SSSs. However, the efficiency parameter of the DF effect is a double-edged sword. A larger $\alpha$ can also trigger dynamically unstable mass transfer. With the increase of $\alpha$, the area experiencing dynamically unstable mass transfer in the initial donor-star mass versus initial WD mass diagram gradually expands. As a consequence, we adopt intermediate efficiency parameters ($\alpha=0.2-0.4$) to model the formation of short-period SSSs.

\section{SIMULATED RESULTS}
\label{sec:result} 
Including the DF process,  we perform a grid of detailed binary evolution models for WD binaries to investigate the formation of two short-period SSSs J0537 and 0035. Some observed and inferred parameters of these two sources are listed in Table 1. The ranges of initial WD mass, initial donor-star mass, and initial orbital period are taken to $M_{\rm wd,i}=0.5-1.4~M_\odot$, $M_{\rm d,i}=0.2-1.0~M_\odot$, and $P_{\rm orb,i}=0.05-4.0~{\rm days}$, respectively. Based on the constrained results, the efficiency parameter $\alpha$ of the DF process is assumed to be in the range of $0.2-0.4$. If an evolutionary model can approximately reproduce the observed or inferred parameters of two short-period SSSs including the orbital period, mass-transfer rate, WD mass, and donor-star mass, we further fine-tune the initial orbital period and initial donor-star mass to obtain the best model.

\subsection{An evolutionary example to a J0537-like system}

When $\alpha=0.3$, our simulations indicate that a WD binary with $M_{\rm wd,i}=0.77~M_\odot$, $M_{\rm d,i}=0.405~M_\odot$, and $P_{\rm orb,i}=0.8~{\rm days}$ can evolve into a J0537-like system. At the current orbital period of $0.147~{\rm days}$ of J0537, the WD binary evolves into an SSS with $M_{\rm wd}=0.798~M_\odot$, $M_{\rm d}=0.365~M_\odot$, and $\dot{M}_{\rm tr}=1.5\times10^{-7}~M_\odot{\rm yr}^{-1}$, which are consistent with the observed and inferred parameters listed in Table~\ref{tab:1}. During the SSS phase, the WD mass increases from $0.773$ to $0.798~M_\odot$, and the mass-transfer rate reaches a maximum value of $2.7\times10^{-7}~M_\odot{\rm yr}^{-1}$. The mass-transfer rate of the system remains in the stable hydrogen burning region for about $1.8\times10^{5}~{\rm yr}$.

Figure \ref{fig:3} shows the evolution of a J0537-like system whose progenitor is a WD binary with $M_{\rm wd,i}=0.77~M_\odot$, $M_{\rm d,i}=0.405~M_\odot$, and $P_{\rm orb,i}=0.8~\rm{days}$. Before the RLOF, the orbital period of the system decreases to $0.134~\rm{day}$ due to the MB mechanism. Meanwhile, the evolutionary tracks of four cases with different efficiency parameters are the same because of the lack of the DF effect. At the stellar age of $t=9.37818~\rm Gyr$, the donor star fills the Roche lobe and transfers hydrogen-rich material onto the WD. The orbital period continuously increases because the mass is transferred from the less massive donor star to the more massive WD. It is clear that the efficiency parameter $\alpha$ of DF process plays a vital role in driving the mass transfer. A larger $\alpha$ naturally gives rises to a more efficient angular momentum loss (see also equation \ref{eq:Jdot_df}), producing a higher mass-transfer rate. As a consequence, a higher mass-transfer rate causes a stronger orbital expansion effect. After the mass transfer of $\sim0.2~\rm Myr$, the orbital period of the system with $\alpha=0.3$ increases to the current orbital period ($0.147~\rm{day}$) of J0537 and two components' masses are consistent with the observed values. Meanwhile, the WD binary with $\alpha=0.3$ has a relatively high mass-transfer rate of $\dot{M}_{\rm tr}=1.5\times10^{-7}~M_\odot{\rm yr}^{-1}$, which is in the stable burning range of accreting material. In the case of $\alpha = 0.2$, the mass-transfer rate is slightly lower than that in $\alpha=0.3$ and is always below the lower limit for stable hydrogen burning. The WD binary without the DF effect ($\alpha=0$) experiences a mass transfer at a relatively low rate of $\sim4\times10^{-9}~M_\odot{\rm yr}^{-1}$. On the contrary, the DF process with $\alpha=0.4$ drives an extremely high mass-transfer rate, which causes the dynamically unstable mass transfer.

In Figure \ref{fig:4}, we present the evolution of mass-ejection rate and accumulation efficiency of the accreting WD of Figure \ref{fig:3} for different values of $\alpha$. If the DF effect is not included, the mass-transfer rate is lower than $\dot{M}_{\rm cr}/8$ and the accreted material is fully ejected from the WD surface, which causes the accumulation efficiency of $\eta=0$ and $\dot{M}_{\rm ej}=\dot{M}_{\rm tr}$. When the donor-star mass decreases to $0.292~M_\odot$, the donor star temporarily decouples from its Roche lobe and terminates mass transfer as its radius contracts on a thermal timescale toward a new thermal equilibrium, leading to the mass-ejection rate to decrease to zero (the donor star continues to lose mass through stellar winds, which carry away orbital angular momentum from the system even after the donor star decouples from its Roche lobe). The DF effect plays a vital role in driving the mass transfer and a larger $\alpha$ can lead to a higher mass-transfer rate and larger mass-accumulation efficiency. During the evolution of the J0537-like system, the mass-transfer rate is in the stable hydrogen burning region and $\eta_{\rm H}=1$. During He burning, the He shell flashes cause substantial mass ejecta with a relatively high mass-ejection rate of $\sim6.0\times10^{-8}~M_\odot \rm yr^{-1}$, corresponding to a mass-accumulation efficiency of $\sim0.4-0.8$. When $\alpha=0.2$, the mass-accumulation efficiency decreases to $\sim0.3-0.6$ due to the relatively weak DF effect.

Figure \ref{fig:5} depicts the rates of AML of the J0537-like system as a function of the donor-star mass. The rate of AML due to the DF effect is approximately 1, 2, and 3 orders of magnitude higher than those due to mass loss, MB, and gravitational radiation, respectively. This implies that the DF effect is the most important mechanism driving the mass transfer and orbital evolution of WD binaries.

\begin{figure*}
\centering
\includegraphics[width=0.9\linewidth,height=0.55\textheight,trim={0 0 0 0},clip]{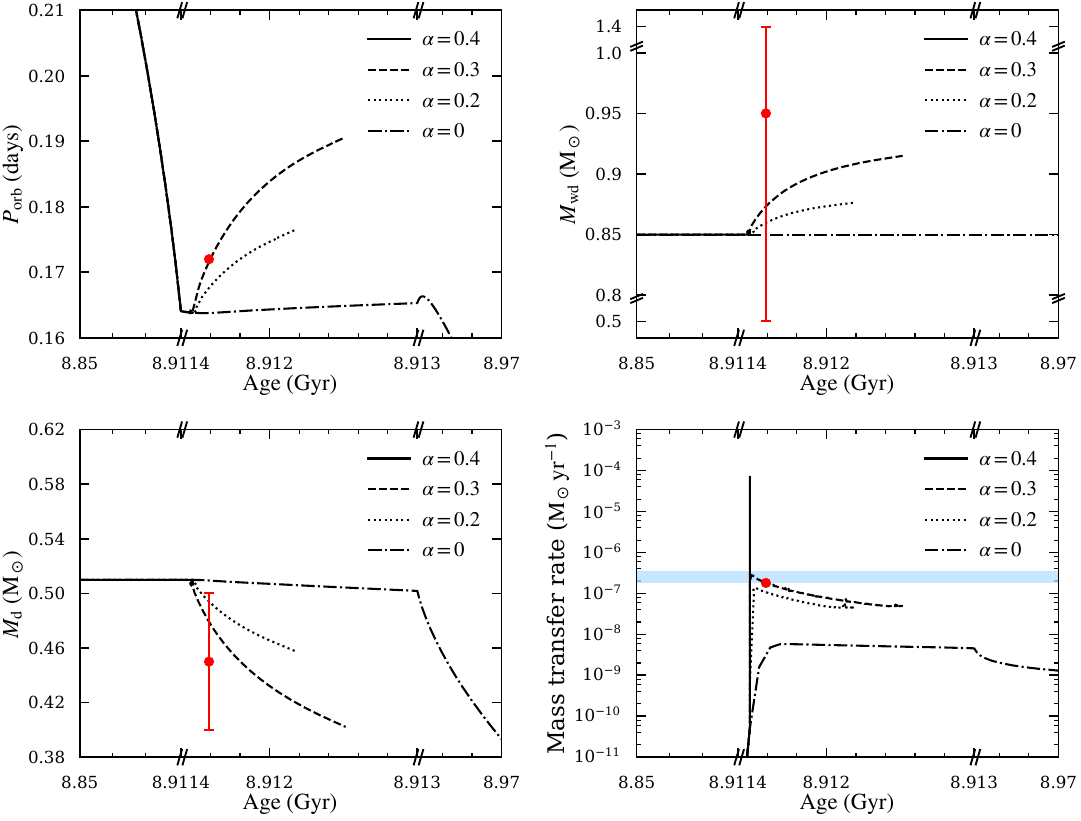}
\caption{Evolution of a WD binary with $M_{\rm wd,i}=0.85~M_\odot$, $M_{\rm d,i}=0.51~M_\odot$, and $P_{\rm orb,i}=1.0~\rm{days}$ in orbital period vs. stellar age (top left panel), WD mass vs. stellar age (top right panel), donor-star mass vs. stellar age (bottom left panel), and mass-transfer rate vs. stellar age (bottom right panel) diagrams. The solid, dashed, dotted, and dashed-dotted curves represent the evolutionary tracks when $\alpha=0.4$, $0.3$, $0.2$, and $0$, respectively. The red filled circles with error bars indicate the observed parameters of 0035. The light blue shaded region in the bottom right panel represents the stable hydrogen burning region of mass-transfer rates.} 
\label{fig:6}
\end{figure*}

\subsection{An evolutionary example to a 0035-like system}

When $\alpha=0.3$, another WD binary with $M_{\rm wd,i}=0.85~M_\odot$, $M_{\rm d,i}=0.51~M_\odot$, and $P_{\rm orb,i}=1.0~\rm days$ evolves into a 0035-like system with $M_{\rm wd}=0.874~M_\odot$, $M_{\rm d}=0.478~M_\odot$, and $P_{\rm orb} = 0.172~\rm days$, and $\dot{M}_{\rm tr}=1.8\times10^{-7}~M_\odot \rm yr^{-1}$. Our simulated results are also consistent with the observed and inferred parameters of 0035 listed in Table 1.

Figure \ref{fig:6} plots the evolution of a WD binary with $M_{\rm wd,i}=0.85~M_\odot$, $M_{\rm d,i}=0.51~M_\odot$, and $P_{\rm orb,i}=1.0~\rm{days}$ in the four cases of $\alpha=0,0.2,0.3$, and 0.4. Their evolutionary tracks are very similar to those in the J0537-like system. Before the RLOF, the orbital period of the system decreases from 1.0 day to 0.164 day due to the strong MB process. At the stellar age of $8.91148~\rm Gyr$, the donor star fills the Roche lobe. Subsequently, four cases have different evolutionary tracks because of different strengths of the DF effect. A larger efficiency parameter $\alpha$ causes a higher rate of AML due to the DF process, driving a higher mass-transfer rate. When $\alpha=0.3$, the mass-transfer rate after the RLOF can sustain the stable hydrogen burning until the WD-MS binary evolves into a 0035-like system. At the stellar age of $8.91159~\rm Gyr$, the orbital period, WD mass, and donor-star mass of the 0035-like system are in good agreement with the observations. After a timescale of $0.11~\rm Myr$, the mass-transfer rate will continuously decline and the accreting WD enters an unstable hydrogen burning stage.

\begin{figure}
\centering
\includegraphics[width=1.0\linewidth,height=0.4\textheight,trim={0 0 0 0},clip]{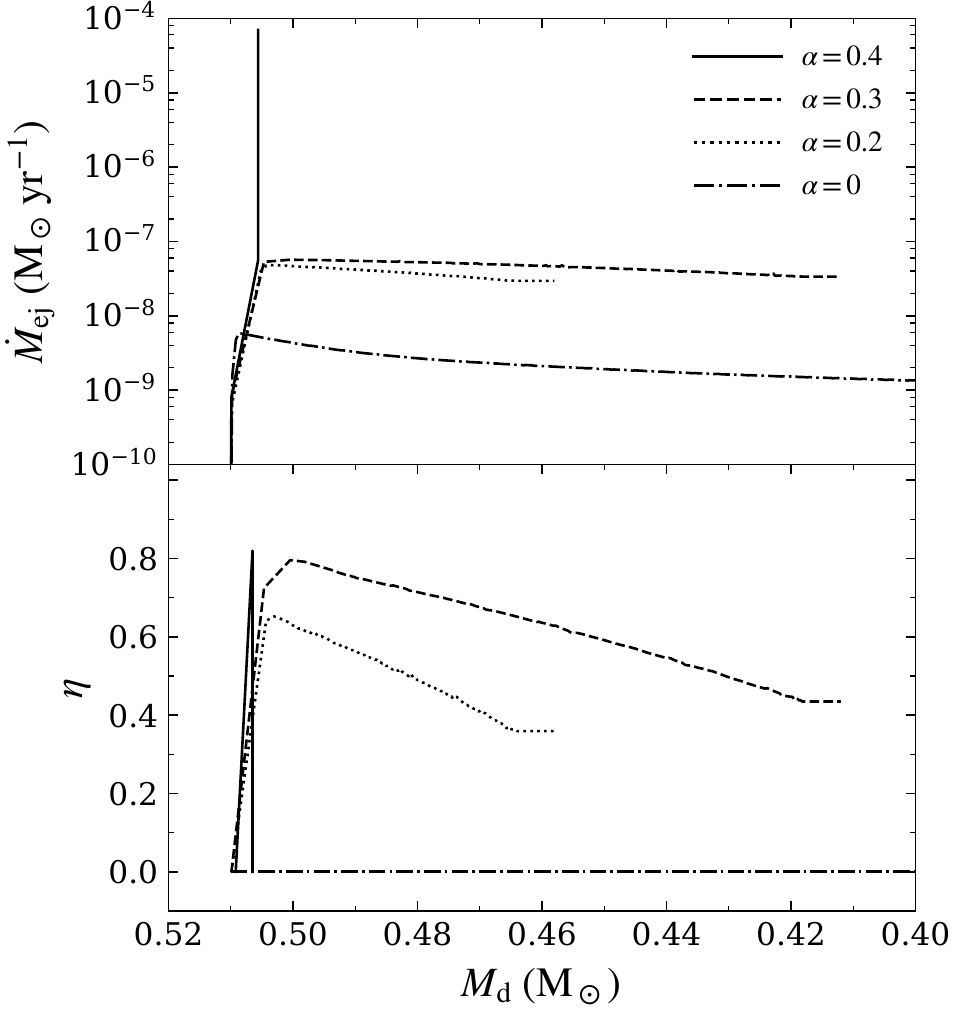}
\caption{Evolution of the WD binary in Figure \ref{fig:6} in the mass-ejection rate vs. donor-star mass (top panel) and mass-accumulation efficiency vs. donor-star mass (bottom panel) diagrams.}
\label{fig:7}
\end{figure}

\begin{figure}
\centering
\includegraphics[width=0.95\linewidth,height=0.3\textheight,trim={0 0 0 0},clip]{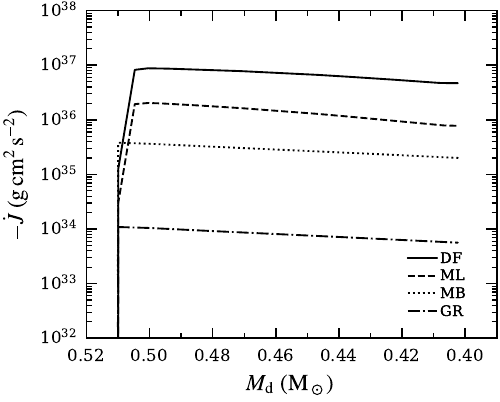}
\caption{Evolution of the 0035-like system (i.e., $\alpha=0.3$) in the rates of AML vs. donor-star masses diagram. The solid, dashed, dotted, and dashed-dotted curves correspond to the rates of AML due to DF, mass loss, MB, and gravitational radiation, respectively.}
\label{fig:8}
\end{figure}

Figure \ref{fig:7} describes the evolution of the mass-ejection rate and mass-accumulation efficiency of the accreting WD in Figure \ref{fig:6}. Figure \ref{fig:8} illustrates the evolution of the rates of AML of the WD binary in Figure \ref{fig:6}. One can see that these two Figures are very similar to Figures 4 and 5. The DF process with $\alpha=0.4$ results in a dynamically unstable mass transfer. When $\alpha\le0.3$, the DF effect with a larger $\alpha$ produces higher mass-ejection rate and larger mass-accumulation efficiency. During the evolution of the 0035-like system (i.e., $\alpha=0.3$), the DF process dominates the mass transfer and orbital evolution.

\section{Discussion}
\label{sec:discussion}
\subsection{Initial Parameter Space of Short-period SSSs}
\label{sec:parameter_space}
To understand the progenitor properties of short-period SSSs, we model the evolution of a large number of WD-MS binaries. During the evolution, a mass-transferring system is thought to enter the short-period SSS phase if its orbital period is shorter than 0.2 days and the mass-transfer rate satisfies $\dot{M}_{\rm cr}/2 \le \dot{M}_{\rm tr} \le \dot{M}_{\rm cr}$. The WD-MS systems are defined as the progenitors of short-period SSSs if their evolution lasts a timescale longer than $10^{4}~\rm yr$ in the short-period SSS phase. An efficiency parameter $\alpha = 0.3$ of the DF can reproduce the observed parameters of the two short-period SSSs J0537 and 0035. For simplicity, we adopt a constant $\alpha = 0.3$ to investigate the initial parameter space of short-period SSSs.

\begin{figure*}
\centering
\includegraphics[width=0.85\linewidth,height=0.55\textheight,trim={0 0 0 0},clip]{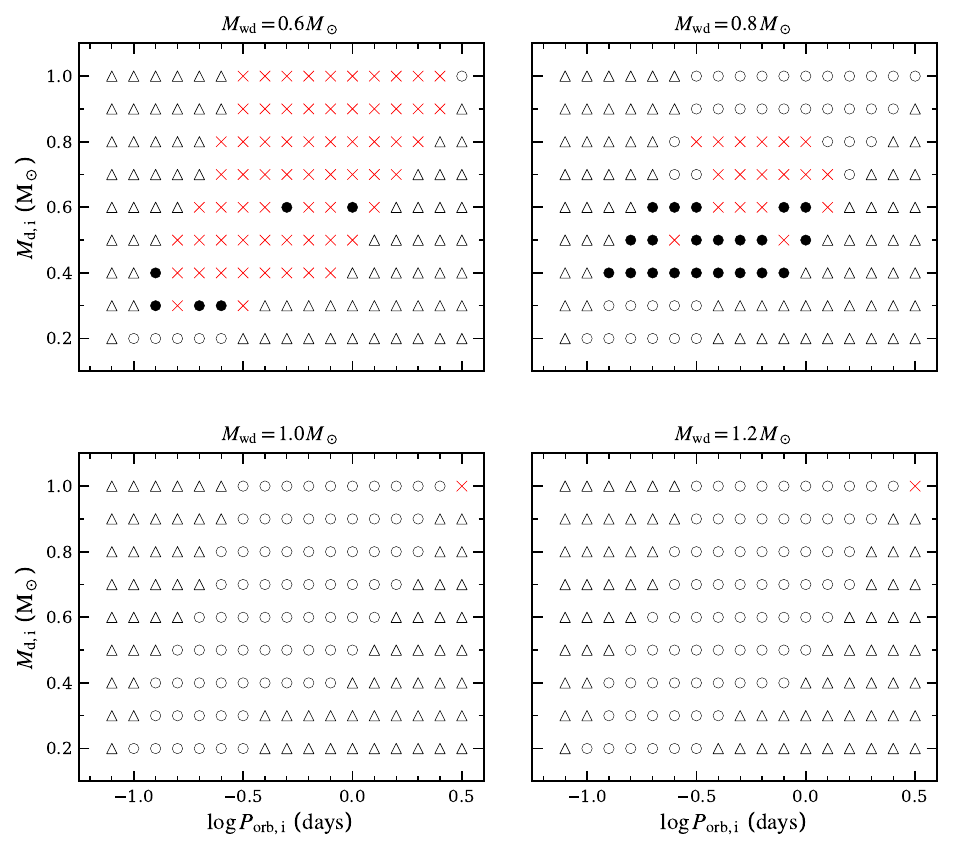}
\caption{Initial parameter space of WD-MS binaries that can evolve toward short-period SSSs in initial donor-star mass vs. initial orbital period diagram. We take the efficiency parameter of the DF process as $\alpha=0.3$. The four panels correspond to $M_{\rm wd,i}=0.6$, $0.8$, $1.0$, and $1.2~M_\odot$. The open triangles represent WD binaries whose donor stars initially fill their Roche lobes or cannot initiate mass transfer in a Hubble time. The Red crosses, open circles, and filled black circles denote WD binaries which experience dynamically unstable mass transfer, dynamically stable mass-transfer without short-period SSS phase, and dynamically stable mass transfer with short-period SSS phase, respectively. }
\label{fig:9}
\end{figure*}

Figure \ref{fig:9} summarizes the evolutionary fates of WD-MS binaries with different initial WD masses in the initial donor-star mass versus initial orbital period diagram. As $M_{\rm wd,i}=0.6~M_\odot$, only six systems with $M_{\rm d,i}=0.3-0.4~M_\odot$, $P_{\rm orb,i}=0.125-0.25~\rm day$ and $M_{\rm d,i}=0.6~M_\odot$, $P_{\rm orb,i}=0.5-1.0~\rm day$ can evolve toward short-period SSSs. For an initial slightly massive WD with $M_{\rm wd,i}=0.8~M_\odot$, 21 systems with $M_{\rm d,i}=0.4-0.6~M_\odot$, $P_{\rm orb,i}=0.125-1.0~\rm day$ are potential progenitors of short-period SSSs However, many systems will experience unstable mass transfer in these two cases because of low WD masses.

In other two cases with $M_{\rm wd,i}=1.0$ and $1.2~M_\odot$, no system experiences unstable mass transfer because of small mass ratio. Meanwhile, no system can evolve toward short-period SSSs. This is because a higher WD mass gives rise to a higher upper limit of accretion rates for steady hydrogen burning. According to equation 1, $\dot{M}_{\rm cr}=4.5\times10^{-7}~M_\odot \rm yr^{-1}$ when $M_{\rm wd,i}=1.0~M_\odot$ and $X=0.7$. Therefore, the lower limit of mass-transfer rates producing SSSs is $\dot{M}_{\rm cr}/2=2.25\times10^{-7}~M_\odot \rm yr^{-1}$, which is difficult to achieve for WD binaries with orbital periods shorter than 0.2 day.

Initial orbital periods also play key factors in forming short-period SSSs. The donor stars with an extremely short initial orbital periods already fills their Roche lobes at the beginning of binary evolution. It is unphysical to initiate RLOF for a zero-age MS star when the formation of a primordial binary system. On the contrary, the low-mass donor star with a relatively long initial orbital period cannot initiate mass transfer in a Hubble time. The shortest and longest initial orbital periods correspond to the left and right boundaries of mass-transferring WD binaries, respectively. Those WD binaries with orbital periods of $0.125-1.0~\rm days$ are potential progenitors of short-period SSSs. 

Compared with Figure 2 of \cite{zhao26}, it seems that our initial parameter space is much smaller than their one. However, the simulations performed by \cite{zhao26} concern the formation of SSSs rather than short-period SSSs. When $M_{\rm wd,i}=0.6$ and $0.8~M_\odot$, the mass transfer of many WD-MS systems is unstable in our parameter space, but these systems could evolve into SSSs in the parameter space of \cite{zhao26}. This difference mainly arises from the different rates of AML in the two models. Compared with the irradiation effect, the DF process can efficiently extract angular momentum and produce a relatively high mass-transfer rate.

\subsection{Orbital-period derivatives predicted by the DF effect}
\label{sec：test_pdot}
\begin{figure}
\centering
\includegraphics[width=1.0\linewidth,trim={0 0 0 0},clip]{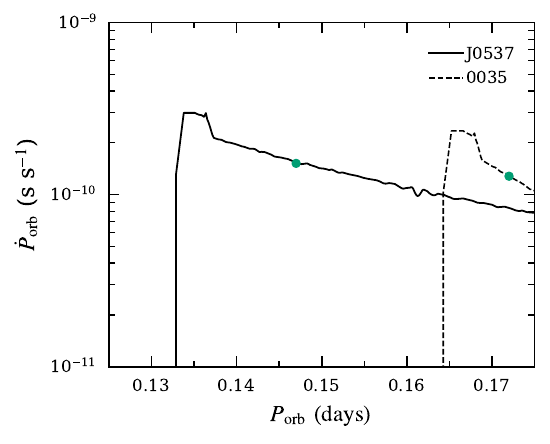}
\caption{Evolution of a J0537-like system (solid curve) and a 0035-like system (dashed line) in $\dot{P}_{\rm orb}$ vs. $P_{\rm orb}$ diagram when $\alpha=0.3$. Green filled circles denote current orbital periods of J0537 and 0035. It is worth emphasizing that our simulated $\dot{P}_{\rm orb}$ are long-term average orbital-period derivatives.}

\label{fig:10}
\end{figure}

According to our calculations, both J0537 and 0035 are experiencing rapid orbital expansion in the current stage. Figure \ref{fig:10} presents the evolution of J0537-like and 0035-like systems in the $\dot{P}_{\rm orb}$ versus $P_{\rm orb}$ diagram. At the current orbital periods, the predicted period derivatives are $\dot{P}_{\rm orb}\simeq1.62\times10^{-10}~{\rm s~s^{-1}}$ and $1.28\times10^{-10}~{\rm s~s^{-1}}$ for J0537 and 0035, respectively.

Four AML mechanisms including the gravitational radiation, mass loss, MB, and DF result in an orbital decay effect. However, the mass transfer from the less massive donor star to the more massive WD causes an orbital expansion effect. Our simulations imply that the orbital expansion effect is stronger than the orbital decay effect for the two short-period SSSs. For a mass-transferring WD binary with a circular orbit, the orbital-period derivative satisfies \citep{fan24}
\begin{equation}
\label{eq:Pdot_P}
\frac{\dot{P}_{\rm orb}}{P_{\rm orb}} = \frac{3\dot{J}}{J} - \frac{3\dot{M}_{\rm d}}{M_{\rm d}}\left[1-\eta q- \frac{q(1-\eta)}{3(1+q)}\right],
\end{equation}
where $\eta=\eta_{\rm H}\eta_{\rm He}$ and $q=M_{\rm d}/M_{\rm wd}$ is the mass ratio of the binary.
At the current stage of J0537, the mass transfer produces a positive period derivative as $\dot{P}_{\rm mt}=- \frac{3\dot{M}_{\rm d}P_{\rm orb}}{M_{\rm d}}\left[1-\eta q- \frac{q(1-\eta)}{3(1+q)}\right]\approx3.25\times10^{-10}~\rm s\,s^{-1}$. On the contrary, the AML results in a negative period derivative as $\dot{P}_{\rm aml}=\frac{3\dot{J}P_{\rm orb}}{J}\approx-1.63\times10^{-10}~\rm s\,s^{-1}$. Therefore, the total period derivative of J0537 is $\dot{P}=\dot{P}_{\rm mt}+\dot{P}_{\rm aml}\approx1.62\times10^{-10}~\rm s\,s^{-1} $. \cite{zhao26} proposed that the irradiation feedback from both the nova eruption and the subsequent accretion luminosity can expand the atmosphere of the companion star and drive a high mass-transfer rate similar to ours. However, there is no efficient AML mechanism like the DF effect in their model. Therefore, the irradiation model predicts a similar $\dot{P}_{\rm mt}$ and a relatively small $\dot{P}_{\rm aml}$, resulting in a much larger $\dot{P}$ than that predicted by the DF model.

Actually, our predicted $\dot{P}_{\rm orb}$ are long-term average values (over a time step in the detailed binary evolution model) rather than instantaneous values. If $\eta_{\rm H}=1$, the mass ejection occurs only during some helium-flash episodes. The recurrence time of helium flashes in cases with stable hydrogen burning is generally $\sim10^3~\rm yr$. Therefore, it is impossible for a decade-long observation to test our predicted average $\dot{P}_{\rm orb}$ on a timescale of $\sim10^3~\rm yr$.

\subsection{Other potential mechanisms for forming short-period SSSs}
\label{sec:cb_disk}
In CVs, a fossil circumbinary (CB) disk could be formed following the common envelope phase and the mass outflow from the accreting WD or its accretion disk may form a CB disk \citep{spru01}. The viscous torque exerted by the disk on the binary provides a positive
feedback between mass-transfer rate and CB disk mass, which results in mass transfer rates of $10^{-8}-10^{-7}~M_\odot\rm yr^{-1}$ \citep{spru01,taam01}. Therefore, the CB disk model could account for mass-transfer rates inferred from the nova-like variables and SSSs observed near the upper limit (3-4 hours) of the period gap \citep{spru01}.

Recently, \citet{liu26} proposed that a surrounding CB disk can explain the rapid orbital decay of WX Cen, a candidate compact binary SSS with a short orbital period of $\sim10~\rm hr$. Their detailed binary evolution models indicated that the tidal torque originating from the resonant interaction between the binary and a surrounding CB disk can drive a high mass-transfer rate that can sustain the stable hydrogen burning on the WD surface. However, the orbital decay effect caused by the CB disk is stronger than the orbital expansion effect due to the mass transfer. Therefore, a CB disk surrounding WD binaries could provide an efficient AML mechanism and lead to the formation of short-period SSSs.

The irradiation effect could also provide a possible formation channel for short-period SSSs. A nova eruption can irradiate and heat the donor star in a CV, resulting in an expansion of the outer layers. Under certain circumstances, the irradiation process arising from the nova eruption can drive mass transfer at a rate of $\sim 10^{-7}~M_\odot\rm yr^{-1}$ in a timescale of $\sim10^3~\rm yr$ after the eruption, providing an evolutionary channel to short-period SSSs J0537 and 0035 \citep{ginz21}. Recently, \cite{zhao26} found that persistent irradiation by accretion luminosity causes significant and
stable expansion of the low-mass donor star and drives a mass-transfer rate to sustain the stable hydrogen burning for over $10^4~\rm yr$. The irradiation effect can directly enhance mass-transfer rates by heating the donor star. However, the rapid mass transfer is triggered by an efficient AML in the DF and CB disk scenarios.

\section{Summary}
\label{sec:summary}
In short-period SSSs, it still remains puzzled  how low-mass donor stars supply high mass-transfer rates ($\sim10^{-7}~M_\odot{\rm yr}^{-1}$) for stable nuclear burning of accreted material on the WDs’ surface. In this work, we propose that the DF effect between a WD binary and the expanding nova shell can efficiently extract orbital angular momentum and drive a high mass-transfer rate like that in SSSs . The rate of AML due to the DF effect is directly proportional to the efficiency parameter $\alpha$. Similar to \cite{nele16}, by studying the influence of the DF process on the mass-transfer stability in the evolution of CVs and the formation of SSSs, we first constrain the DF efficiency parameter to be $\alpha=0.2-0.4$.

Including the DF effect with $\alpha=0.3$, the WD binaries with $M_{\rm wd,i}=0.77~M_\odot$, $M_{\rm d,i}=0.405~M_\odot$, $P_{\rm orb,i}=0.8~{\rm days}$ and $M_{\rm wd,i}=0.85~M_\odot$, $M_{\rm d,i}=0.51~M_\odot$, $P_{\rm orb,i}=1.0~{\rm days}$ are potential progenitors of short-period SSSs J0537 and 0035, respectively. Our detailed binary evolution models show that the evolution of these two progenitors can reproduce the observed orbital periods, WD masses, donor masses, and inferred mass-transfer rates. After the mass transfer initiates, the DF effect dominates their orbital evolution and mass transfer, producing mass-transfer rates of $\dot{M}_{\rm tr}=1.5\times10^{-7}$ and $1.8\times10^{-7}~M_\odot{\rm yr}^{-1}$ for the J0537-like and 0035-like systems, respectively. Therefore, the DF effect between a WD binary and the expanding nova shell could be responsible for the formation of short-period SSSs.

\vspace{2cm}
We thank the referee for a very careful reading and constructive comments that have led to the improvement of the manuscript. This work was partially funded by the National Natural Science Foundation of China (Grant No. 12673038) and the Natural Science Foundation of Shandong Province (Grant No. ZR2025MS43).

\bibliography{ref}
\bibliographystyle{aasjournal}

\end{document}